\documentclass[11pt]{article}

\usepackage[margin=1in]{geometry}
\usepackage{natbib}
\usepackage{authblk}
\usepackage[hidelinks]{hyperref}
\usepackage{graphicx, amsmath, tikz, float, comment, array, multirow, booktabs, makecell, tabularx, ragged2e, authblk, setspace, hanging,tabularx, lineno, bbding, subfig, algorithm2e, indentfirst, tabularx, amssymb, titlesec} 
\usepackage{listings}
\usepackage{courier}
\usepackage{graphicx}
\usepackage[bb=px]{mathalfa} 
\usepackage{color}
\usepackage[makeroom]{cancel}
\setcitestyle{aysep={}}

\title{Variational exact recursive Bayes for fitting marked point process models}
    \author[1,*]{Rachael Ren}
\author[1]{Mevin B. Hooten}
\author[2]{Toryn L.J. Schafer}
\author[2]{Benjamin Hoose}
\author[3]{Jamie N. Womble}
\author[3]{Scott Gende}

\affil[1]{Department of Statistics and Data Science, The University of Texas at Austin, Austin, TX, USA}
\affil[2]{Department of Statistics, Texas A\&M University, College Station, TX, USA}
\affil[3]{Glacier Bay National Park
and Preserve and Southeast Alaska Network, National Park Service, Juneau, AK, USA}
\affil[*]{\textit{email:} \href{mailto:rren@utexas.edu}{rren@utexas.edu}}
\date{}

\DeclareMathOperator*{\argmin}{arg\,min}

\RestyleAlgo{ruled}
\SetKwInput{KwParams}{Parameters}

\SetKwBlock{FirstStage}{First Stage:}{\ensuremath{\text{Output: $\big\{ \hat{\boldsymbol{\beta}}^{(k)} | \mathbf{s}, n \big\}_{k = 1}^K$ }}}

\SetKwBlock{InterStage}{Intermediate Stage:}{\ensuremath{\text{Output: $\big\{ \Lambda^{(k)}(\mathcal{S}) \big\}_{k = 1}^K$}}}

\SetKwBlock{SecondStage}{Second Stage:}{\ensuremath{\text{Output: $\big\{ {\boldsymbol{\beta}}_+^{(k)} | \mathbf{s}, n \big\}_{k = 1}^K$ }}}

\SetKwBlock{InterStageTwo}{Intermediate Stage:}{\ensuremath{\text{Output: }\Big\{\big( \hat{\boldsymbol{\mu}}_{\alpha}, \hat{\boldsymbol{\Sigma}}_{\alpha} \big)^{(k)}\Big\}_{k = 1}^K}}

\SetKwBlock{ThirdStage}{Third Stage:}{\text{Output: $\big\{ (\boldsymbol{\alpha}_+, \boldsymbol{\beta}_+)^{(k)} | \mathbf{m}, \mathbf{s}, n\big\}_{k = 1}^K$ }}

\SetKwBlock{DoParallel}{do in parallel for $k = 1, \dots, K$}{end}

\newcolumntype{C}{ >{ \arraybackslash \Centering } X }

\begin{document}
\maketitle

\begin{abstract}
Marked point process (MPP) models are useful for analyzing point pattern data that have observed marks. We consider MPP models that capture both spatial heterogeneity and the relationship between point intensity and mark values. Similar to other spatial point process models, current exact Bayesian methods for fitting MPP models are computationally expensive because they require approximating an intractable integral each time parameters are updated. We leverage the computational speed of variational inference (VI) and parallel computing resources using a multi-stage recursive Bayes framework to obtain fast and exact Bayesian inference for MPP model parameters and derived quantities. We demonstrate this approach using a simulation study and analyze marked point pattern data on loggerhead sea turtle (\textit{Caretta caretta}) nesting and harbor seal (\textit{Phoca vitulina}) demography.
\end{abstract}


Ecological survey data are often treated as presence-only observations \citep[i.e., location data that lack information where species were absent;][]{Pearce2006}. Presence-only data are commonly modeled as a spatial point process (SPP), where event locations are based on a latent spatial intensity function \citep{WartonShepherd2010, Renner2015, Hefley2016}. Additional data corresponding to each observed location, which are commonly referred to as marks, may also be collected. These marks can be real-, integer-, categorical-, object-, or function-valued. In such cases, we are interested in fitting a marked point process (MPP) model in which the primary goals are to learn about the spatial intensity function, the distribution of marks, and the relationship between the two. We focus on MPP models where the event locations are in $\mathbb{R}^2$ and the data consist of the random number of observed events and their associated random real-, integer-, or categorical-valued marks.

Similar to other spatial point process models, MPP models are often computationally expensive to fit because the likelihood includes an intractable integral. This is especially true in the Bayesian setting because the integral is necessarily approximated each time the parameters are updated, making traditional Bayesian computational methods \citep[i.e., conventional MCMC;][]{GelfandSmith1990} infeasible for large datasets. Approximate Bayesian approaches have been applied for fitting MPP models; for instance, \citet{Illian2012} showed that using the integrated nested Laplace approximation \citep[INLA;][]{Rue2009} method to obtain approximate marginal posterior distributions was both fast and accurate for modeling marked point pattern data. However, exact methods that allow for inference from the joint posterior distribution may be desirable for some applications to obtain accurate inference on derived quantities.

Another popular approximate Bayesian computational method is variational inference \citep[VI;][]{Jordan1999}, which is often used in machine learning methods \citep{Blei2017}. Although VI is known to be fast and scalable for large datasets, scalable algorithms for VI often underestimate variance and, in some cases, correlation among parameters \citep{Blei2017}. 

Recursive Bayes (also referred to as sequential inference) methods offer an exact Bayesian alternative to traditional MCMC \citep{Särkkä2013, Chopin2013}. More recently, a recursive Bayes framework known as prior-proposal recursive Bayes \citep[PPRB;][]{Hooten2021} has been shown to significantly improve the computational efficiency of fitting various ecological models \citep{McCaslin2020, Leach2022, Hooten2023, Hooten2024, Ren2026}. 

In a conventional two-stage implementation of PPRB, we partition the data into two subsets $\mathbf{y} := (\mathbf{y}_1, \mathbf{y}_2)^\prime$ and denote the unknown parameters of interest as $\boldsymbol{\theta}$. In the first stage of the algorithm, we use the prior for $\boldsymbol{\theta}$ and the likelihood for $\mathbf{y}_1$ to sample from the transient posterior distribution $[\boldsymbol{\theta} | \mathbf{y}_1] \propto [\mathbf{y}_1 | \boldsymbol{\theta}] [\boldsymbol{\theta}]$ using MCMC. To simplify notation, we use $[\cdot]$ to represent a probability distribution hereafter \citep{GelfandSmith1990}. In the second stage, we use the transient posterior distribution as a prior distribution for $\boldsymbol{\theta}$ to obtain exact inference from the full posterior distribution
\begin{align*}
    [\boldsymbol{\theta} | \mathbf{y}] &\propto [\mathbf{y} | \boldsymbol{\theta}][\boldsymbol{\theta}]\\
    &\propto [\mathbf{y}_2 | \mathbf{y}_1, \boldsymbol{\theta}] [\mathbf{y}_1 | \boldsymbol{\theta}][\boldsymbol{\theta}]\\
    &\propto [\mathbf{y}_2 | \mathbf{y}_1,\boldsymbol{\theta}][\boldsymbol{\theta} | \mathbf{y}_1].
\end{align*}
Furthermore, if we also use the transient posterior distribution as a proposal distribution in the second stage, the Metropolis-Hastings (MH) ratio reduces to a ratio of conditional likelihoods $\big[\mathbf{y}_2 | \mathbf{y}_1, \boldsymbol{\theta}^{(*)}\big]/\big[\mathbf{y}_2 | \mathbf{y}_1, \boldsymbol{\theta}^{(k-1)}\big]$.
One main benefit of the recursive Bayes multi-stage construction is the potential to parallelize evaluating the conditional likelihood $[\mathbf{y}_2 | \mathbf{y}_1,\boldsymbol{\theta}]$ between stages. This can result in order of magnitude improvements in computational efficiency for cases where evaluating $[\mathbf{y}_2 | \mathbf{y}_1,\boldsymbol{\theta}]$ is particularly expensive.

\citet{Ren2026} showed that fitting spatial point process (SPP) models using a multi-stage recursive Bayes algorithm facilitated exact Bayesian inference from the joint posterior distribution while also improving computational efficiency when compared to a conventional MCMC algorithm. Extending this framework to MPP models, however, is non-trivial when we allow for an interaction between point intensity and mark values because we must learn additional parameters that depend on upstream parameters, a scenario in which sample degeneracy (also referred to as particle collapse) is likely to arise. This is especially true when there is a lack of conjugate priors for the downstream parameters. 

We propose an extended recursive Bayes framework for fitting MPP models that leverages the computational speed of variational inference and parallel computing resources to obtain exact Bayesian inference from the joint posterior distribution. In Section 2, we provide an overview of MPPs, their theoretical properties, and modeling strategies. Section 3 outlines our recursive Bayes framework for fitting MPP models, including a variational inference strategy, which we refer to as Variational Exact Recursive Bayes (VERB). In Section 4, we conduct two simulation studies to compare the inference and computational performance of VERB to a conventional MCMC algorithm. We then apply our method to marked point process data on loggerhead sea turtle (\textit{Caretta caretta}) nesting on Ossabaw Island, GA, USA and harbor seal (\textit{Phoca vitulina}) demography in Johns Hopkins Inlet, AK, USA in Sections 5 and 6, respectively.

\section{Spatial and Marked Spatial Point Processes}

We consider a subspace of interest $\mathcal{S} \subset \mathbb{R}^2$, which we refer to as the spatial domain. 
A spatial point process, which we denote using $S$, is a stochastic process that gives rise to a spatial point pattern $\mathbf{s}:= \{\mathbf{s}_i\}_{i = 1}^n$, a finite set of events with random cardinality $n$. The events, which we denote using a two-dimensional vector $\mathbf{s}_i := (s_{i1}, s_{i2})^\prime$, are irregularly spaced within $\mathcal{S}$ according to a probability distribution that is characterized by a non-negative continuous intensity function
\begin{equation*}
    \lambda(\mathbf{u}) = \lim_{|\text{d}\mathbf{u}| \rightarrow 0} \frac{\mathbb{E}\big(N(\text{d}\mathbf{u})\big)}{|\text{d}\mathbf{u}|},
\end{equation*} for any spatial location $\mathbf{u} \in \mathcal{S}$ where $N(\cdot)$ represents a counting measure.

If we let $A$ and $B$ be any bounded and disjoint subsets of $\mathcal{S}$, then for an inhomogeneous Poisson point process, i) $N(B)$ follows a Poisson distribution with rate parameter $\Lambda(B) := \int_{B} \lambda(\mathbf{u})\text{d}\mathbf{u}$ and ii) $N(A)$ and $N(B)$ are conditionally independent random variables. Furthermore, if the intensity function $\lambda$ is assumed to be a random field rather than a deterministic function, then the SPP is referred to as a Cox Process, also known as a doubly stochastic Poisson process \citep{Cox1955}. In particular, the log-Gaussian Cox Process \citep[LGCP;][]{Moller1998} assumes $\lambda(\mathbf{u}) = \exp\{\eta(\mathbf{u})\}$ where $\eta$ is a Gaussian random field. 

We can extend any of these spatial point process definitions to a marked point process in which the events lie in the product space $S \times M$ where $M$ denotes the mark process, which assigns mark values according to a probability distribution. Consequently, each observed event has an associated spatial location and mark value $m$. We will now focus on SPP and MPP modeling, but additional details on spatial and marked point processes and their theoretical properties can be found in \citet{Illian2008} and \citet{Gelfand2010}.

\section{Marked Spatial Point Process Modeling}

To fit an MPP that models the SPP and mark process jointly, we specify an SPP and conditional mark model $[S,M] \propto [M | S][S]$.
We first consider the spatial point process likelihood $[S]$. It follows from the definition of the inhomogeneous Poisson point process in the previous section that the likelihood that jointly models the spatial locations $\mathbf{s}$ and random cardinality $n$ can be expressed as \begin{equation}
    \big[\mathbf{s}, n ] = \frac{\prod_{i = 1}^{n} \lambda(\mathbf{s}_i)}{n! \exp\bigl( \Lambda(\mathbf{\mathcal{S}})\bigr)}.
    \label{eq:SPP_full_lik}
\end{equation}
Moreover, if we assume the spatial distribution of the modeled populations is explained by covariates, we can model the intensity function $\lambda(\mathbf{s}_i)$ in \eqref{eq:SPP_full_lik} as a function of spatially varying covariates
\begin{equation}
    \lambda(\mathbf{u}, \beta_0, \boldsymbol{\beta}) = f(\beta_0 + \mathbf{x}^\prime(\mathbf{u})\boldsymbol{\beta}),
    \label{eq:intensity}
\end{equation}
where $f$ is a positive and  strictly increasing differentiable function, $\mathbf{x}(\mathbf{u})$ is a $p_s \times 1$ vector of covariates at location $\mathbf{u}$, and $\beta_0$ and $\boldsymbol{\beta}$ denote the unknown intercept and coefficients, respectively. We assume the conventional link function $f(\cdot) = \exp(\cdot)$ for now, but this can be relaxed using an alternative link function or by applying a basis expansion on the covariates, which we expand on in the following section. Using the intensity function in \eqref{eq:intensity}, it follows that $\Lambda(\mathcal{S})$ in the likelihood \eqref{eq:SPP_full_lik} also depend on $\beta_0$ and $\boldsymbol{\beta}$.

The covariates $\mathbf{x}(\mathbf{u})$ may vary continuously within $\mathcal{S}$, but in practice, we often observe them on a regular spatial grid, which we denote using $\mathbf{a} := \{\mathbf{a}_l\}_{l = 1}^L$. Additionally, the integral $\Lambda(\mathcal{S}, \beta_0, \boldsymbol{\beta})$ in \eqref{eq:SPP_full_lik} is intractable and must be approximated using methods such as numerical quadrature based on $\mathbf{a}$ as the quadrature points.

For the conditional mark distribution $[M|S]$, recall that mark values $\mathbf{m}$ can be real-, integer-, or categorical-valued, thus the choice of conditional mark distribution should match the support of the mark space $M$. If we assume that the random mark values can also be explained by environmental covariates, we can model the mean of the conditional mark distribution using $g(\mu_m(\mathbf{u}))$ where 
\begin{equation}
    \mu_m(\mathbf{u}) = \alpha_0 + \mathbf{w}^\prime(\mathbf{u})\boldsymbol{\alpha} + \gamma\lambda(\mathbf{u}, \boldsymbol{\beta}),
    \label{eq:cond_mean}
\end{equation}
$\mathbf{w}(\mathbf{u})$ is a $p_m \times 1$ vector of covariates at location $\mathbf{u}$, and $g(\cdot)$ is a link function. We include the spatial point process intensity $\lambda(\mathbf{u}, \boldsymbol{\beta})$ in \eqref{eq:cond_mean} to allow the conditional mark distribution to depend on the spatial intensity and learn about its relationship to the marks. In \eqref{eq:cond_mean}, we exclude the intercept $\beta_0$ in the form of the intensity function (i.e., we use $\lambda(\mathbf{u}, \boldsymbol{\beta}) = \exp\{\mathbf{x}^\prime(\mathbf{u})\boldsymbol{\beta}\}$) to avoid identifiability issues with $\alpha_0$.

To augment the coefficient vectors, we let $\boldsymbol{\beta}_+ : = (\beta_0, \boldsymbol{\beta})^\prime$ and $\boldsymbol{\alpha}_+ := (\alpha_0, \boldsymbol{\alpha}, \gamma)^\prime$. The full posterior distribution can be written as
\begin{equation}
      [\boldsymbol{\beta}_+, \boldsymbol{\alpha}_+ | \mathbf{m}, \mathbf{s}, n] \propto [\mathbf{m} |  \boldsymbol{\beta}_+, \boldsymbol{\alpha}_+][\mathbf{s}, n | \boldsymbol{\beta}_+][\boldsymbol{\alpha}_+][\boldsymbol{\beta}_+]. \label{eq:full_post}
\end{equation}

Recall that evaluating the spatial point process likelihood $[\mathbf
{s}, n | \boldsymbol{\beta}_+]$ \eqref{eq:intensity} can be computationally intensive because of the intractable integral $\Lambda(\mathcal{S}, \boldsymbol{\beta}_+)$. This is especially true within a conventional MCMC algorithm because the integral is necessarily approximated each time the parameters are updated. Following \citet{Ren2026}, we use a multi-stage recursive Bayes framework to fit the SPP model $[S]$. Furthermore, we extend the framework to fit the MPP models efficiently while facilitating exact Bayesian inference from the full posterior distribution \eqref{eq:full_post} in Section 4.

\subsection{Accounting for Additional Spatial and Mark Heterogeneity}

For ecological data, the intensity function in \eqref{eq:intensity} and conditional mean mark distribution in \eqref{eq:cond_mean} may be insufficient to characterize the spatial and mark heterogeneity (i.e., the spatial and mark heterogeneity may not be explained well by the available covariates alone). Instead, it is common to include spatial random fields (e.g., a Gaussian random field) to model both the spatial intensity and the conditional mark process to account for the unexplained spatial heterogeneity. Including Gaussian random fields in the intensity function \eqref{eq:intensity} and conditional mark mean \eqref{eq:cond_mean} specifications, we have $\lambda(\mathbf{u}) = \exp\big\{\beta_0 + \mathbf{x}^\prime(\mathbf{u})\boldsymbol{\beta} + \eta_s(\mathbf{u})\big\}$ and $g(\mu_m(\mathbf{u})) = \alpha_0 + \mathbf{w}^\prime(\mathbf{u})\boldsymbol{\alpha} + \gamma\lambda(\mathbf{u}, \boldsymbol{\beta}) + \eta_m(\mathbf{u})$, where $\eta_s(\mathbf{u})$ and $\eta_m(\mathbf{u})$ are Gaussian random fields for the spatial and conditional mark process, respectively. Note that with the addition of $\eta_s(\mathbf{u})$ to the intensity function, the SPP model is now referred to as an LGCP model.

\citet{Dovers2024} showed that transforming the x- and y- coordinates using a smoothing spline and including it in the spatial intensity served as a good approximation to an LGCP model and is a computationally efficient alternative to learning a latent Gaussian field. Similarly, performing a basis expansion on the coordinates can help account for additional spatial dependence \citep{Hefley2017, Cressie2022}. \citet{Ren2026} applied a neural network basis expansion to the covariates in an inhomogeneous Poisson process intensity function to model harbor seal pup spatial heterogeneity and found that it was sufficient in capturing the complexity of the spatial point pattern. 

For the MPP models, we can perform any of these strategies at both the SPP level for modeling $[S]$ and the conditional mark level for modeling $[M | S]$. If we assume that we can approximate $\eta_s(\mathbf{u})$ and $\eta_m(\mathbf{u})$ with a basis expansion on the coordinates, we can write the intensity and conditional mark mean as $\lambda(\mathbf{u}) = \exp\big\{\beta_0 + \mathbf{x}^\prime(\mathbf{u})\boldsymbol{\beta}_{(1:p_s)} + \mathbf{z}^\prime(\mathbf{u})\boldsymbol{\beta}_{-(1:p_s)}\big\}$ and $g(\mu_m(\mathbf{u})) = \alpha_0 + \mathbf{w}^\prime(\mathbf{u})\boldsymbol{\alpha}_{(1:p_m)} + \mathbf{v}^\prime(\mathbf{u})\boldsymbol{\alpha}_{-(1:p_m)} + \gamma\lambda(\mathbf{u}, \boldsymbol{\beta}))$, respectively where $\mathbf{z}(\mathbf{u})$ is a $r_s \times 1$ vector of basis functions evaluated at location $\mathbf{u}$ and $\mathbf{v}(\mathbf{u})$ is is a $r_m \times 1$ vector of basis functions evaluated at location $\mathbf{u}$.

\section{Recursive Bayes Framework for Marked Point Process Models}

We propose a three stage algorithm for fitting an MPP model, where the first two stages fit the SPP model recursively following \citet{Ren2026} and the third stage fits the conditional mark model as described in Section 3. Similar to recursive Bayes methods for capture recapture models \citep{Hooten2023, Hooten2024}, we partition the SPP data by type where the first partition consists of all event locations $\mathbf{s}$ and the second partition consists of only $n$, which allows us to decompose the likelihood into two terms $[\mathbf{s}, n | \beta_0, \boldsymbol{\beta}] = [\mathbf{s} | \boldsymbol{\beta}, n][n | \beta_0, \boldsymbol{\beta}]$. Note that the intercept term $\beta_0$ is not identifiable in the conditional form of the SPP likelihood $[\mathbf{s} | n,  \boldsymbol{\beta}]$ because it cancels in the numerator and denominator. It is also important to note that this conditional form of the likelihood is known to be well approximated using logistic regression after performing a data augmentation of pseudo-absences, also referred to as background points \citep[i.e., locations where events were not present;][]{BermanTurner1992, WartonShepherd2010}.

In practice, we use the logistic regression approximation to fit the first stage, which can be fit using Bayesian or non-Bayesian methods as outlined in \citet{Johnson2022} and \citet{Ren2026}. It is important to note that although the intercept estimated in the logistic regression model is not relevant to the SPP model, its inclusion is necessary during estimation to adjust for the background sample size \citep{Fieberg2021}. We refer to this intercept using $\beta_{LR}$ hereafter. In the intermediate stage, we use each of the transient posterior realizations $\{\boldsymbol{\beta}^{(k)} | \mathbf{s}, n\}_{k = 1}^K$ to compute the corresponding values of $\{\Lambda^{(k)}(\mathcal{S}, \boldsymbol{\beta})\}_{k = 1}^K$. The second stage MH ratio is fast because we are able to fetch the pre-computed value of $\Lambda(\mathcal{S}, \boldsymbol{\beta})$, the most computationally intensive term in the model. Additionally, \citet{Ren2026} showed that defining the transformed variable $\zeta = g(\beta_0) = e^{\beta_0}$ and setting the prior distribution $[\zeta] = \text{Gamma}(a_\zeta,b_\zeta)$ allows us to use a Gibbs update for $\zeta$, $[\zeta | \cdot] = \text{Gamma}\big(a_\zeta + n, b_\zeta + \Lambda(\mathcal{S}, \boldsymbol{\beta})\big).$ After back-transforming the realizations from the $\zeta$ full-conditional distribution and filtering the $\boldsymbol{\beta}_+$ proposals using the aforementioned MH correction, we have obtained a sample from $[\boldsymbol{\beta}_+ | \mathbf{s}, n]$, which represents a new transient posterior distribution for the MPP model. Finally, we incorporate the mark data $\mathbf{m}$ in the third stage using an MH correction for the full joint posterior distribution. Conveniently, after fitting the first and second stage, using the new transient posterior distribution as the proposal for $\boldsymbol{\beta}_+$ results in cancellations
\begin{align}
    r &= \frac{\Big[\mathbf{m}| \boldsymbol{\beta}_{+}^{(*)}, \boldsymbol{\alpha}_{+}^{(*)}\Big]\Big[\boldsymbol{\alpha}_{+}^{(*)}\Big]
    \Big[\mathbf{s}, n | \boldsymbol{\beta}_{+}^{(*)}\Big] \Big[\boldsymbol{\beta}_{+}^{(*)}\Big] \Big[\boldsymbol{\alpha}_{+}^{(k-1)}, \boldsymbol{\beta}_{+}^{(k-1)}\Big]_*}
    {\Big[\mathbf{m}| \boldsymbol{\beta}_{+}^{(k-1)}, \boldsymbol{\alpha}_{+}^{(k-1)}\Big] \Big[\boldsymbol{\alpha}_{+}^{(k-1)}\Big]
    \Big[\mathbf{s}, n | \boldsymbol{\beta}_{+}^{(k-1)}\Big] \Big[\boldsymbol{\beta}_{+}^{(k-1)}\Big] \Big[\boldsymbol{\alpha}_{+}^{(*)}, \boldsymbol{\beta}_{+}^{(*)}\Big]_*} \label{eq:mh3_1}\\
    &= \frac{\Big[\mathbf{m}| \boldsymbol{\beta}_{+}^{(*)}, \boldsymbol{\alpha}_{+}^{(*)}\Big]
    \Big[\boldsymbol{\alpha}_{+}^{(*)}\Big]
    \Big[\boldsymbol{\beta}_{+}^{(*)} | \mathbf{s}, n\Big]
    \Big[\boldsymbol{\alpha}_{+}^{(k-1)} | \boldsymbol{\beta}_{+}^{(k-1)}, \mathbf{m} \Big]_* \Big[\boldsymbol{\beta}_{+}^{(k-1)} | \mathbf{s}, n\Big]}
    {\Big[\mathbf{m}| \boldsymbol{\beta}_{+}^{(k-1)}, \boldsymbol{\alpha}_{+}^{(k-1)}\Big] \Big[\boldsymbol{\alpha}_{+}^{(k-1)}\Big]
    \Big[\boldsymbol{\beta}_{+}^{(k-1)} | \mathbf{s}, n\Big]
    \Big[\boldsymbol{\alpha}_{+}^{(*)} | \boldsymbol{\beta}_{+}^{(*)}, \mathbf{m} \Big]_* \Big[\boldsymbol{\beta}_{+}^{(*)} | \mathbf{s}, n\Big]} \label{eq:mh3_2}\\
    &= \frac{\Big[\mathbf{m}| \boldsymbol{\beta}_{+}^{(*)}, \boldsymbol{\alpha}_{+}^{(*)}\Big]
    \Big[\boldsymbol{\alpha}_{+}^{(*)}\Big]
    \Big[\boldsymbol{\alpha}_{+}^{(k-1)} | \boldsymbol{\beta}_{+}^{(k-1)}, \mathbf{m} \Big]_*}
    {\Big[\mathbf{m}| \boldsymbol{\beta}_{+}^{(k-1)}, \boldsymbol{\alpha}_{+}^{(k-1)}\Big] \Big[\boldsymbol{\alpha}_{+}^{(k-1)}\Big]
    \Big[\boldsymbol{\alpha}_{+}^{(*)} | \boldsymbol{\beta}_{+}^{(*)}, \mathbf{m} \Big]_*}, \label{eq:mh3_3}
\end{align}
where the $*$ subscript for a probability distribution denotes a proposal distribution.

\subsection{Gaussian MPP Example}

To demonstrate fitting the MPP model in stages, let us first suppose our data arise from the following MPP model:
\begin{align*}
    [\mathbf{m} | \boldsymbol{\alpha}_+, \boldsymbol{\beta}_+] &= \prod_{i = 1}^n \text{N}(\mu_m(\mathbf{s}_i), \sigma_m^2)\\
    [\mathbf{s}, n | \boldsymbol{\beta}_+] &= \frac{\prod_{i = 1}^{n} \lambda(\mathbf{s}_i, \boldsymbol{\beta}_+)}{n! \exp\bigl( \Lambda(\mathbf{\mathcal{S}}, \boldsymbol{\beta}_+) \bigr)}\\
    [\boldsymbol{\alpha}_+] &= \text{N}_{p_m}(\boldsymbol{\mu}_\alpha, \boldsymbol{\Sigma}_\alpha)\\
    [\boldsymbol{\beta}_+] &= \text{N}_{p_s}(\boldsymbol{\mu}_\beta, \boldsymbol{\Sigma}_\beta),
\end{align*}
where $\lambda(\mathbf{\cdot)}$ and $\mu_m(\cdot)$ are defined as \eqref{eq:intensity} and \eqref{eq:cond_mean}, respectively. After fitting the SPP model in the first two stages, we then jointly propose $\boldsymbol{\beta}_+$ and $\boldsymbol{\alpha}_+$ in the third stage. Note that we have obtained realizations from the transient posterior distribution $[\boldsymbol{\beta}_{+} | \mathbf{s}, n]$ in the second stage, and the full-conditional distribution for $\boldsymbol{\alpha}_+$ follows a Gaussian distribution. Thus, each iteration $k$ in the third stage only involves comparing a ratio of Gaussian distributions $\Big[\mathbf{m}| \boldsymbol{\beta}_{+}^{(*)}, \boldsymbol{\alpha}_{+}^{(*)}\Big]/\Big[\mathbf{m}| \boldsymbol{\beta}_{+}^{(k-1)}, \boldsymbol{\alpha}_{+}^{(k-1)}\Big]$ and sampling from a Gaussian distribution, both of which are fast to compute. Additionally, the Gibbs update for $\boldsymbol{\alpha}_+$ results in high MH acceptance rates.

However, for many other conditional mark model specifications, we either do not have a closed-form update or they involve a large data augmentation that is computationally prohibitive. It is crucial that the proposal for $\boldsymbol{\alpha}_+$ is (1) accurate to avoid sample degeneracy and (2) fast to compute for each transient posterior realization of $\boldsymbol{\beta}_+$. We propose adding an additional intermediate stage between the second and third stage that uses VI to compute an improved proposal distribution for every realization of $\boldsymbol{\beta}_+$, in parallel. 

\subsection{VERB: Variational Exact Recursive Bayes}

To obtain an optimal joint proposal distribution $[\boldsymbol{\alpha}_+, \boldsymbol{\beta}_+]_*$ in the third stage, we aim to find a distribution that approximates the conditional distribution $[\boldsymbol{\alpha}_+, \boldsymbol{\beta}_+ | \mathbf{m}, \mathbf{s}, n] = [\boldsymbol{\alpha}_+  | \boldsymbol{\beta}_+, \mathbf{m}][\boldsymbol{\beta}_+ | \mathbf{s}, n]$. Note that we have already obtained realizations from the second term $[\boldsymbol{\beta}_+ | \mathbf{s}, n]$ in the second stage. The remaining challenge is to find an approximate distribution for $[\boldsymbol{\alpha}_+  | \boldsymbol{\beta}_+, \mathbf{m}]$ for each transient posterior realization of $\boldsymbol{\beta}_+$. We use VI to obtain an approximate proposal distribution because it is fast, scales well for large datasets, and aligns with the Bayesian framework.

To approximate $[\boldsymbol{\alpha}_+  | \boldsymbol{\beta}_+, \mathbf{m}]$ using VI, we posit a family of approximate distributions (i.e., a variational family) $\mathcal{Q}$ and aim to find the optimal member of the family $[\cdot]_{q^*}$ such that $[\boldsymbol{\alpha}_+]_{q^*} = \argmin_{[\boldsymbol{\alpha}_+]_{q^*} \in \mathcal{Q}} \text{KL}([\boldsymbol{\alpha_+}]_{q^*} \, || \, [\boldsymbol{\alpha}_+ | \boldsymbol{\beta}_+, \mathbf{m}])$. In practice, the Kullback-Liebler (KL) divergence is intractable, thus we aim to find the member of the family that maximizes the evidence lower bound \citep[ELBO;][]{Blei2017}, $\text{ELBO}(q) = E\big[\log[\boldsymbol{\alpha}_+, \boldsymbol{\beta}_+, \mathbf{m}]\big] - E\big[ \log [\boldsymbol{\alpha}_+]_q\big],$ which is proportional to the negative KL divergence. The ELBO can be optimized using algorithms such as coordinate ascent variational inference \citep[CAVI;][]{Blei2017}, stochastic gradient descent \citep[SGD;][]{Robbins1951}, or adaptive moment estimation \citep[Adam;][]{Kingma2014}. Compared to traditional MCMC, VI algorithms tend to converge with significantly fewer iterations. Furthermore, we can parallelize the VI approximation across the transient posterior realizations of $\boldsymbol{\beta}_+$ for increased efficiency. As a result, we have the optimized variational parameters of $[\boldsymbol{\alpha}_+]_{q^*}$ for each realization of $\boldsymbol{\beta}_+$ to recall in the third stage MH correction.

Using the joint proposal distribution above, the MH ratio in the third stage becomes $r = \Big[\mathbf{m}| \boldsymbol{\beta}_{+}^{(*)}, \boldsymbol{\alpha}_{+}^{(*)}\Big]
    \Big[\boldsymbol{\alpha}_{+}^{(*)}\Big]
    \Big[\boldsymbol{\alpha}_{+}^{(k-1)} \Big]_{q^*} \Big/ \Big[\mathbf{m}| \boldsymbol{\beta}_{+}^{(k-1)}, \boldsymbol{\alpha}_{+}^{(k-1)}\Big] \Big[\boldsymbol{\alpha}_{+}^{(k-1)}\Big]
    \Big[\boldsymbol{\alpha}_{+}^{(*)} \Big]_{q^*}$ The resulting MH ratio is efficient to compute by fetching the pre-computed values of the variational parameters. Furthermore, if the variational distribution $[\boldsymbol{\alpha}_+]_{q^*}$ is a good approximation for the true distribution $[\boldsymbol{\alpha}_+ | \boldsymbol{\beta}_+, \mathbf{m}]$, using it as a proposal distribution results in a high MH acceptance rate for the third stage.

Recall that $\boldsymbol{\beta}$ in the first stage can be estimated using Bayesian or non-Bayesian methods. \citet{Ren2026} found that using exact Bayesian methods for the first stage (e.g., HMC and MCMC using the P\'olya-Gamma data augmentation) resulted in a computational bottleneck in the multi-stage algorithm because they involved large data augmentations and were not able to be parallelized. Alternatively, maximum likelihood-based estimation methods were fast and provided an asymptotically equivalent Gaussian proposal distribution. However, if a fully Bayesian algorithm is desired, then we can use the VI strategy presented above to obtain a Bayesian estimate for $\boldsymbol{\beta}$ in the first stage. If we denote the optimal variational distribution for $\boldsymbol{\beta}$ as $[\boldsymbol{\beta}]_{q^*}$ and use it as a proposal for $\boldsymbol{\beta}$ in the second stage, the second stage MH ratio to update $\beta_0$ and $\boldsymbol{\beta}$ jointly reduces to $r = \big[ \mathbf{s}, n | \boldsymbol{\beta}_+^{(*)} \big] 
    \big[ {\boldsymbol{\beta}}^{(*)} \big] 
    \big[ {\boldsymbol{\beta}}^{(k-1)} \big]_{q^*} \big/ \big[ \mathbf{s}, n | \boldsymbol{\beta}_+^{(k-1)} \big] 
    \big[ {\boldsymbol{\beta}}^{(k-1)} \big] 
    \big[ {\boldsymbol{\beta}}^{(*)} \big]_{q^*}.$
The full multi-stage algorithm for fitting an MPP model with VERB is summarized in Algorithm 1.

\begin{algorithm}
 \setstretch{0.8}
\DontPrintSemicolon
\SetAlgoLined
\footnotesize

\FirstStage{
\KwData{$\mathbf{s}$}
\KwParams{$\boldsymbol{\beta}$}
\While{\text{ELBO has not converged}}{
    Update variational parameters $\hat{\boldsymbol{\mu}}_\beta$ and $\hat{\boldsymbol{\Sigma}}_\beta$ using CAVI.
}
Obtain $K$ samples of $\boldsymbol{\beta}$ from $\text{N}\big(\hat{\boldsymbol{\mu}}_\beta, \hat{\boldsymbol{\Sigma}}_\beta\big)$.
}

\vspace{1em}
\InterStage{
\KwIn{$\big\{ \hat{\boldsymbol{\beta}}^{(k)} | \mathbf{s}, n \big\}_{k = 1}^K$}
\DoParallel{
    Approximate $\Lambda^{(k)}(\mathcal{S}, \boldsymbol{\beta})$ using $\hat{\boldsymbol\beta}^{(k)} | \mathbf{s}, n$.
}
}

\vspace{1em}
\SecondStage{
\KwData{$n$}
\KwParams{$\beta_0, \, \boldsymbol{\beta}$}
\For{$k = 1, \dots, K$}{
    Propose $\zeta^{(*)} \sim \text{Gamma}\big(a + n, b + \Lambda^{(*)}(\mathcal{S}, \boldsymbol{\beta}) \big)$ and set $\beta_0^{(*)} = \log\big(\zeta^{(*)}\big)$.\;
    Propose $\boldsymbol{\beta}^{(*)} \sim \text{Unif}\Big( \big\{ \hat{\boldsymbol{\beta}}^{(k)} |  \mathbf{s}, n \big\}_{k = 1}^K \Big)$ and fetch corresponding $\Lambda^{(*)}(\mathcal{S},\boldsymbol{\beta})$. \;
    Accept $\boldsymbol{\beta}_+^{(*)}$ w.p. $\big[ \mathbf{s}, n | \boldsymbol{\beta}_+^{(*)}\big]
    \big[ \boldsymbol{\beta}^{(*)} \big] \big[\boldsymbol{\beta}^{(k+1)}\big]_{q^*} / \big[\mathbf{s}, n |  \boldsymbol{\beta}_+^{(k-1)}\big] \big[ \boldsymbol{\beta}^{(k-1)} \big] \big[\boldsymbol{\beta}^{(*)}\big]_{q^*}$.
    }
}

\vspace{1em}
\InterStageTwo{
\KwIn{$\big\{  \boldsymbol{\beta}_+^{(k)} | \{ \mathbf{s}_i \}, n \big\}_{k = 1}^K$}
\DoParallel{
   \While{ELBO has not converged}{
    Update variational parameters $\hat{\boldsymbol{\mu}}^{(k)}_\alpha$ and $\hat{\boldsymbol{\Sigma}}^{(k)}_\alpha$.
   }
}
}

\vspace{1em}
\ThirdStage{
\KwData{$\mathbf{m}$}
\KwParams{$\boldsymbol{\alpha}_+, \boldsymbol{\beta}_+$}

\For{$k = 1, \dots, K$}{
    Propose $\boldsymbol{\beta}_+^{(*)} \sim \text{Unif}\Big( \big\{ \boldsymbol{\beta}_+^{(k)} |  \mathbf{s}, n \big\}_{k = 1}^K \Big)$ and sample corresponding $\boldsymbol{\alpha}_+^{(*)} \sim [\boldsymbol{\alpha}_+^{(*)}]_{q^*}$\;
    Accept $(\boldsymbol{\alpha}_+, \boldsymbol{\beta}_+)^{(*)}$ w.p. $\big[\mathbf{m} | \boldsymbol{\alpha}_+^{(*)}, \boldsymbol{\beta}_+^{(*)}\big] \big[\boldsymbol{\alpha}_+^{(*)}\big] \big[\boldsymbol{\alpha}_+^{(k-1)} \big]_{q^*} / \big[\mathbf{m} | \boldsymbol{\alpha}_+^{(k-1)}, \boldsymbol{\beta}_+^{(k-1)}\big] \big[\boldsymbol{\alpha}_+^{(k-1)}\big] \big[\boldsymbol{\alpha}_+^{(*)} \big]_{q^*}$
}
}
\caption{Multi-stage MPP with VERB}
\end{algorithm}

\section{Simulation Study}

We demonstrate the multi-stage algorithm with VERB using two simulation studies. The simulations fit distinct MPP models to data with binary-valued and count-valued marks, respectively. We fit both models using a single-stage conventional MCMC algorithm for comparison using a 24-core machine with 3.68 GHz processors and 192 GB of RAM. 

For each simulation study, we simulated the spatial point pattern $\mathbf{s}$ using the same $p_s = 3$ covariates. We additionally simulated the mark values using the same $p_m = 3$ covariates and the intensity function given in  \eqref{eq:intensity}. We used $L = 250{,}000$ quadrature points and $m = 200{,}000$ background points.

\subsection{Binary Marks}

\begin{figure}
    \centering
    \includegraphics[width = 0.9\linewidth]{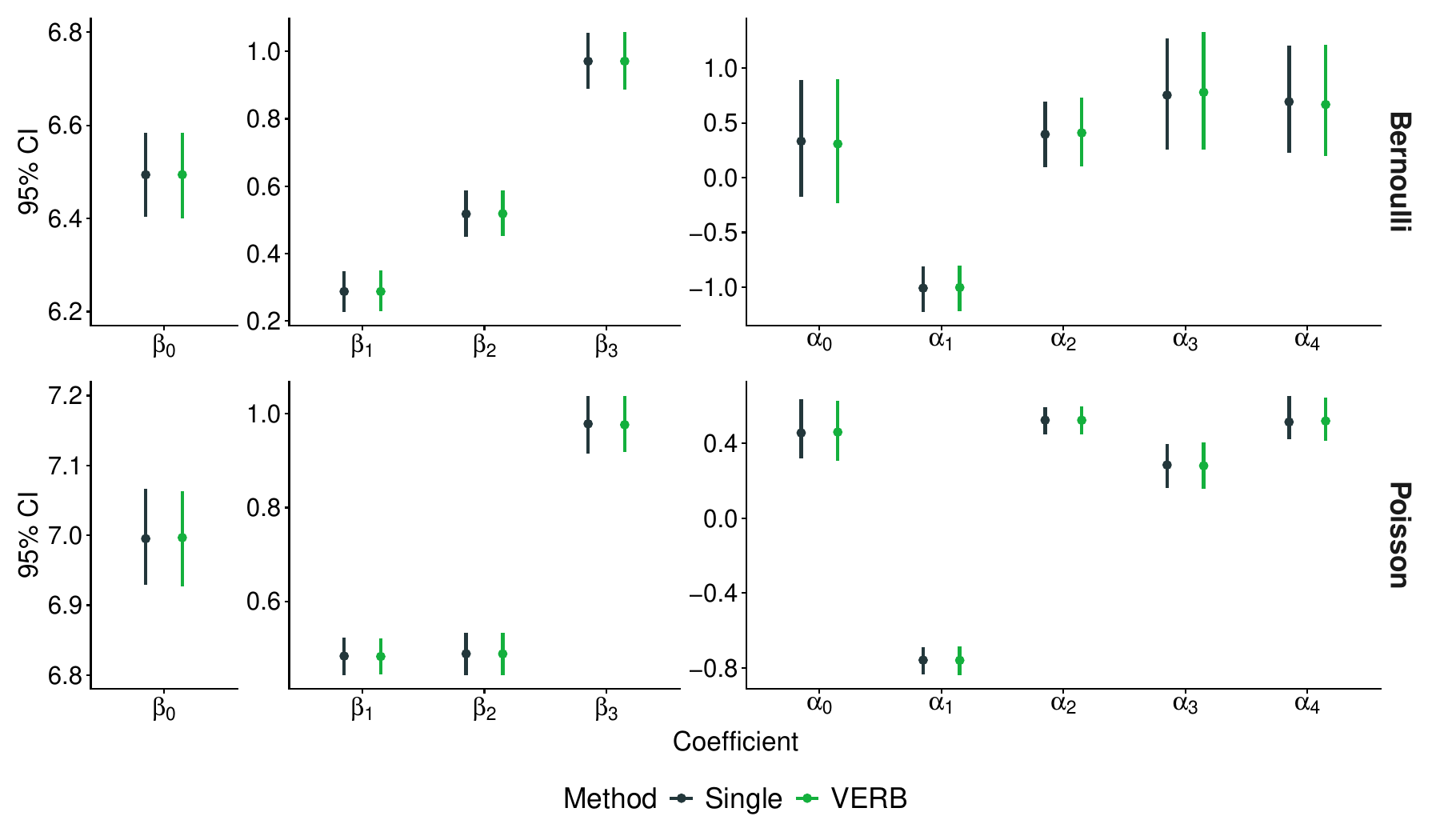}
    \caption{Marginal 95\% posterior credible interval comparison for each parameter across methods. The results for the simulated Bernoulli and Poisson marks are shown on the top and bottom rows, respectively.}
    \label{fig:margpost}
\end{figure}

We simulated binary-valued marks from the conditional distribution $[\mathbf{m} | \mathbf{s}, n] = \prod_{i = 1}^n p_i^{m_i}(1 - p_i)^{1 - m_i},$ where $p_i = \text{logit}^{-1}
(\alpha_0 + \mathbf{x}^\prime(\mathbf{s}_i)\boldsymbol{\alpha} + \gamma\lambda(\mathbf{s}_i))$. For the VERB algorithm, we augmented latent P\'olya-Gamma variables to fit the first-stage logistic regression model using CAVI \citep{Polson2013, Durante2018}. We assumed the variational family $\mathcal{Q} = [\boldsymbol{\beta}]_{q^*} \prod_{i = 1}^n [z_i]_{q^*}$ where $z_i$ are local P\'olya-Gamma latent variables. \citet{Durante2018} showed that the data augmentation and variational family assumption allow us to derive conjugate updates for $\boldsymbol{\beta}$ and $z_i$ for $i = 1, \dots, n$. We apply the same data augmentation strategy and CAVI algorithm to fit the logistic regression model in the third stage (Appendix A). However, similar to \citet{Durante2018}, we observed that CAVI tended to underestimate the variance and covariance values for both $\boldsymbol{\beta}$ and $\boldsymbol{\alpha}_+$, resulting in poor acceptance rates for the third stage MH correction. To alleviate this, we used our CAVI mean estimates, $\hat{\boldsymbol{\mu}}_\alpha$ and  $\hat{\boldsymbol{\mu}}_\beta$, to apply a Laplace approximation for the variational variance-covariance parameters, $\hat{\boldsymbol{\Sigma}}_\beta$ and $\hat{\boldsymbol{\Sigma}}_\alpha$,
\begin{align}
    \hat{\boldsymbol{\Sigma}}_\beta &= \big( \mathbf{X}^\prime\text{diag}(\boldsymbol{\omega}_\beta)\mathbf{X} + \boldsymbol{\Sigma}_{\beta}^{-1}\big)^{-1}\\
    \hat{\boldsymbol{\Sigma}}_\alpha &= \big(\mathbf{W}^\prime \text{diag}(\boldsymbol{\omega}_\alpha)\mathbf{W}+ \boldsymbol{\Sigma}_{\alpha}^{-1}\big)^{-1},
\end{align}
where $\mathbf{X} = (\mathbf{x}_1, \dots, \mathbf{x}_{p_S})$, $\mathbf{W} = (\mathbf{w}_1, \dots, \mathbf{w}_{p_M})$, and $\boldsymbol{\omega}_\beta$ and $\boldsymbol{\omega}_\alpha$ are $n \times 1$ vectors with entries $\lambda(\mathbf{s}_i, \hat{\boldsymbol{\mu}}_\beta)/(1 + \lambda(\mathbf{s}_i, \hat{\boldsymbol{\mu}}_\beta))^2$ and $\exp( \mathbf{w}^\prime(\mathbf{s}_i)\hat{\boldsymbol{\mu}}_\alpha)/\big( 1 + \exp( \mathbf{w}^\prime(\mathbf{s}_i)\hat{\boldsymbol{\mu}}_\alpha)\big)^2$ for $i = 1, \dots, n$, respectively.
After the correction, the MH acceptance rates for the second and third stage were 0.53 and 0.80, respectively. Figure \ref{fig:margpost} compares the resulting marginal posterior distributions for both the multi-stage algorithm with VERB and single-stage methods. It is evident from Figure \ref{fig:margpost} that fitting the MPP models using the multi-stage algorithm with VERB results in nearly identical inference for the parameters compared to a conventional MCMC algorithm. Table \ref{tab:ess} compares the computational efficiency between the two methods using seconds per effective sample for each parameter. The multi-stage method with VERB resulted in two orders of magnitude level of improvement when compared to the single-stage conventional MCMC algorithm. This is due to both an improvement in Markov chain mixing and computation time, where the latter scales with the number of computational cores.

\begin{table}[H]
\centering 
\begin{tabular}{llccc}
\toprule
 & & $\beta_0$ & $\boldsymbol\beta$ & $\boldsymbol\alpha$ \\
\midrule
\multirow{2}{*}{Bernoulli}
    & Single-stage & 0.200 & 0.179 & 1.630 \\
    & VERB         &  0.001 &  0.002 &  0.002 \\
\midrule
\multirow{2}{*}{Poisson}
    & Single-stage & 1.334 & 1.294 & 3.454 \\
    & VERB         &  0.004 & 0.004 &  0.004 \\
\bottomrule
\end{tabular}
\caption{Seconds per effective sample comparison across methods for each parameter for both Bernoulli and Poisson conditional mean mark models. The average seconds per effective sample were taken across $\boldsymbol{\beta}$ and $\boldsymbol{\alpha}$ values. Lower values indicate more efficient sampling.}
 \label{tab:ess}
\end{table}

\subsection{Count Marks}

We simulated count-valued marks from the conditional distribution $[\mathbf{m} | \mathbf{s}, n] = \prod_{i = 1}^n \xi_i^{m_i}e^{-m_i}/m_i!$ where $\xi_i = \exp(\alpha_0 + \mathbf{x}^\prime(\mathbf{s}_i)\boldsymbol{\alpha} + \gamma\lambda(\mathbf{s}_i))$. For the VERB algorithm, we again used the P\'olya-Gamma data augmentation and CAVI to fit the first-stage logistic regression model. For the third stage Poisson regression model, we used fixed-form variational Bayes to optimize a multivariate Gaussian variational distribution \citep[Appendix B;][]{Honkela2010}. The MH acceptance rates for second and third stage were 0.52 and 0.44, respectively. Figure \ref{fig:margpost} compares inference for the VERB and single-stage methods. Similar to the binary marks simulation, fitting the MPP models using VERB resulted in inference that was almost identical to conventional MCMC. However, VERB improved computational efficiency by three orders of magnitude for almost all parameters (Table \ref{tab:ess}). 

\section{Case Study: Loggerhead Sea Turtle Clutch Size}

\begin{figure}
    \centering
    \includegraphics[width=0.6\linewidth]{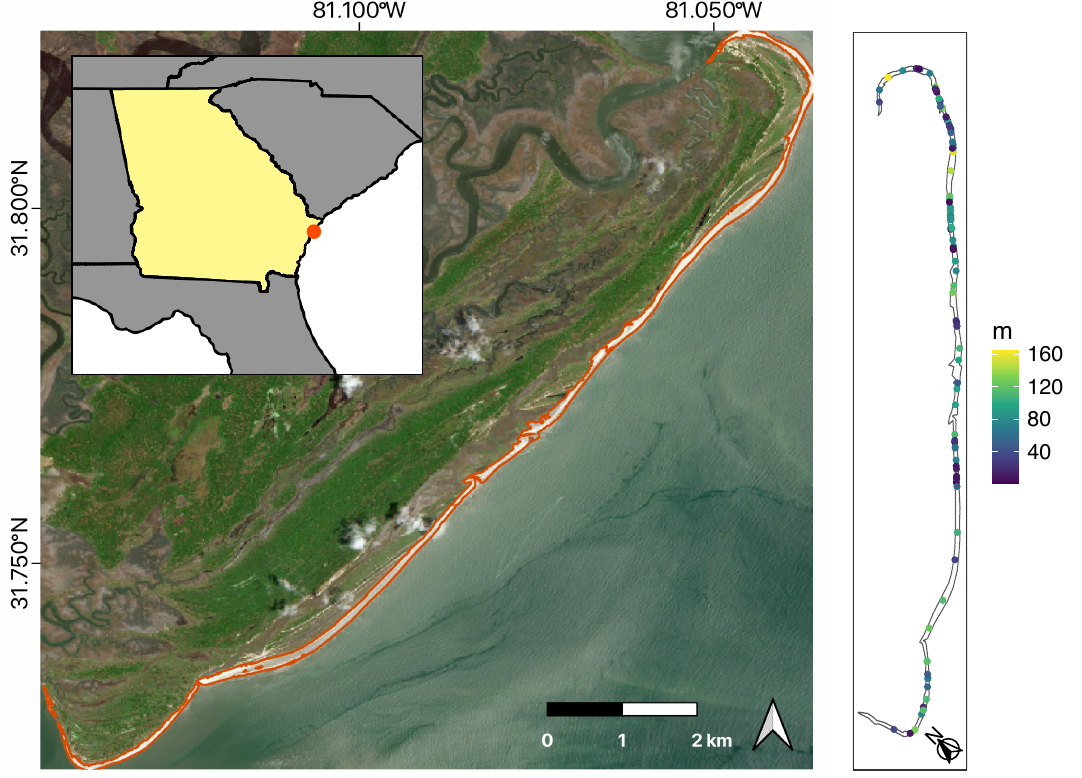}
    \caption{A Sentinel-2 image of the eastern coast of Ossabaw Island, GA, USA in 2018 (left). The study area is outlined in orange. The top left inlay marks the location of Ossabaw Island in orange. The locations and mark values for each  nest monitored in 2018 are shown on the right.}
    \label{fig:ossabaw}
\end{figure}

Loggerhead sea turtles are classified as a federally threatened species under the Endangered Species Act \citep{ESA1973}. One main conservation interest is determining which environmental factors drive both nest site selection and hatching success \citep{Foley2006, Pietroluongo2023}. \citet{Whitesell2022} monitored all beaches on Ossabaw Island, the third largest barrier island in Georgia, USA, to identify locations of loggerhead sea turtle nests during the 2018 nesting season (May 3, 2018 to September 26, 2018). All five beaches on Ossabaw Island are connected and are found on the eastern coast of the island (Figure \ref{fig:ossabaw}). For each monitored nest ($n = 102$; Figure \ref{fig:ossabaw}), the number of unhatched eggs were recorded along with covariate information such as average moisture, average temperature, dip and strike, and average vegetation \citep{Whitesell2022}. 

\citet{Whitesell2022} fit a structural equation model (SEM) to estimate the direct and indirect effects of nest characteristics and environmental factors on loggerhead sea turtle hatching success. This allowed them to estimate the effects of these covariates on the observed nests. To extend this analysis to learn about loggerhead sea turtle nest site selection across the entire study area and its impact on hatching success, we fit an MPP model to the nest locations and the number of unhatched eggs, which is an indicator of nest success.

We modeled the SPP intensity as
\begin{align}
    \lambda(\mathbf{s}_i, \boldsymbol{\beta}_+) &= \exp\{\beta_0 + \mathbf{x}^\prime(\mathbf{s}_i)\boldsymbol{\beta}_{(1:3)} + \mathbf{z}^\prime(\mathbf{s}_i)\boldsymbol{\beta}_{(4:6)}\}\\
    \mu_i &= \exp\{\alpha_0 + \mathbf{w}^\prime(\mathbf{s}_i) \boldsymbol{\alpha}_{(1:2)} +  \mathbf{v}^\prime(\mathbf{s}_i) \boldsymbol{\alpha}_{(3:5)} + \alpha_6\lambda(\mathbf{s}_i, \boldsymbol{\beta}_+)\}
\end{align}
where $\mathbf{x}(\mathbf{s}_i)$ consist of moisture, average temperature, and dip, and $\mathbf{w}(\mathbf{s}_i)$ consist of elevation and average temperature at nest location $\mathbf{s}_i$. The terms $\mathbf{z}(\mathbf{s}_i)$ and $\mathbf{v}(\mathbf{s}_i)$ denote neural network basis functions evaluated at nest location $\mathbf{s}_i$ and were trained using the nest locations and number of unhatched eggs (i.e., marks), respectively. We learned the basis function neural network weights using the extreme learning machine \citep[ELM;][]{Huang2006} scheme and used the Gaussian error linear units \citep[GELU;][]{hendrycks2016gelu} activation function. 

We chose to model the conditional number of unhatched eggs using a negative binomial distribution to allow for overdispersion in the count data
\begin{equation*}
    [\mathbf{m} | \mathbf{s}, n, \boldsymbol{\beta_+}] = \prod_{i = 1}^n \frac{\Gamma(m_i + \phi)}{\Gamma(\phi)\Gamma(m_i + 1)} \bigg( \frac{\mu_i}{\mu_i + \phi}\bigg)^{y_i} \bigg( \frac{\phi}{\mu_i + \phi}\bigg)^\phi, \label{eq:mean_NB}
\end{equation*}
where $\mu_i = \mathbb{E}[m_i | \mathbf{s}_i]$ denotes the heterogeneous conditional mean and $\phi \in \mathbb{R}^+$ denotes the global dispersion parameter. To approximate $[\boldsymbol{\alpha}_+ | \mathbf{m}, \boldsymbol{\beta}_+]$ using VI, we used an empirical Bayes plug-in estimator for $\phi$ and the P\'olya-Gamma data augmentation to derive CAVI updates for $\boldsymbol{\alpha}_+$ and local PG variables $z_i$ for $i = 1, \dots, n$ (Appendix C).

\begin{figure}
    \centering
    \includegraphics[width=0.4\linewidth]{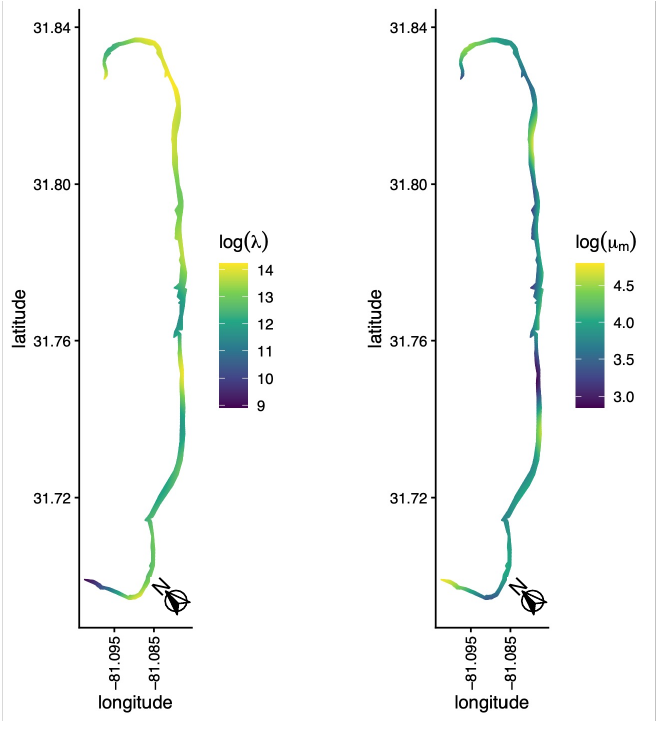}
    \caption{Posterior summary of log intensity (left) and log mean number of unhatched turtle eggs (right).}
    \label{fig:turtle_post_summary}
\end{figure}

We used the VERB algorithm to fit the MPP model with $L = 27{,}824$ quadrature points on a machine with 12 cores and 32 GB of RAM. The entire algorithm required approximately one minute to run. Table \ref{tab:turtle_coef} shows the posterior mean and 95\% credible intervals for each of the coefficients associated with environmental covariates. Figure \ref{fig:turtle_post_summary} shows the posterior mean of $\log\lambda$ and $\log\mu$ across the study domain. Our model allowed us to infer that average moisture and average temperature had a significant positive effect on loggerhead sea turtle nest site selection, while dip had a significant negative effect. Elevation had a significant negative effect on the number of unhatched eggs, while average temperature and spatial intensity had moderate negative effects on the number of unhatched eggs. These results support findings in \citet{Whitesell2022}, where they found elevation, which provides protection from washover events, and temperature to have a strong positive effect on hatching success.

\begin{table}
    \centering
    \footnotesize
    \begin{tabularx}{0.85\textwidth}{X X X}
        \toprule
         &  posterior mean & 95\% credible interval \\
         \hline
         $\beta_0$ & 12.99 &  (12.74, 13.24)\\
         $\beta_{\text{moist}}$ &  0.38 &  (0.18, 0.58) \\
         $\beta_{\text{temp}}$ & 0.49 & (0.21, 0.77) \\
         $\beta_{\text{dip}}$ & -0.34 & (-0.63, -0.06) \\
         \hline
         $\alpha_0$ & 4.18 & (3.91, 4.39)\\
         $\alpha_\text{elev}$ & -0.20 & (-0.41, 0.01)\\
         $\alpha_\text{temp}$ & -0.30 & (-0.50, -0.09)\\
         $\gamma$ &  -0.15 & (-0.48, 0.12)\\
         \bottomrule
    \end{tabularx}
    \caption{Posterior summary of intensity and mark coefficients.}
    \label{tab:turtle_coef}
\end{table}

\section{Case Study: Harbor Seal Demography}

\begin{figure}
    \centering
    \includegraphics[width=0.7\linewidth]{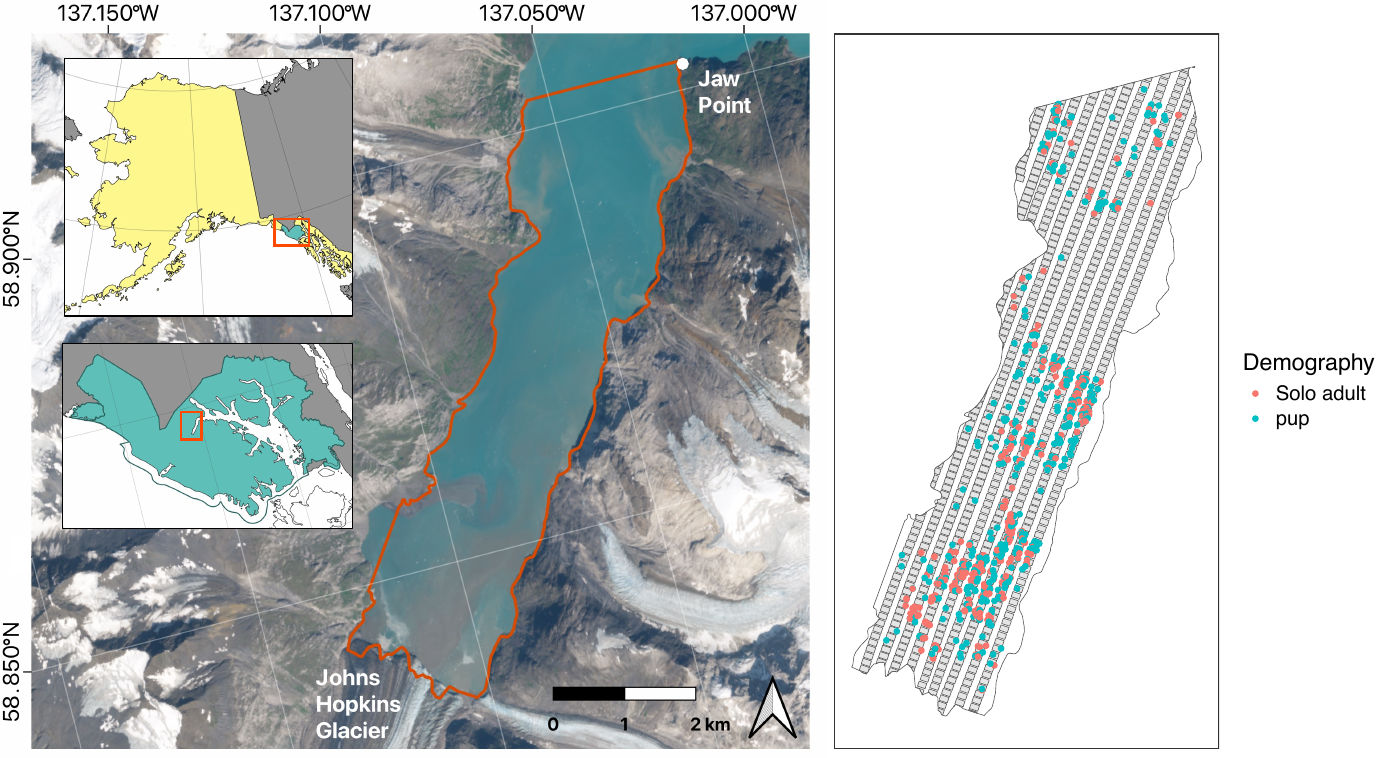}
    \caption{A Sentinel-2 satellite image of Johns Hopkins Inlet in 2019 (left). The study area is outlined in orange. The top and bottom inlay show the locations of Glacier Bay National Park and Johns Hopkins Inlet in orange, respectively. The observation windows, adult locations, and their corresponding mark values for the June 21, 2007 survey date are shown on the right.}
    \label{fig:JHI}
\end{figure}

Johns Hopkins Inlet (Tsalxaan Niyaadé Wool’éex’i Yé) is a tidewater glacial fjord in Glacier Bay National Park (Figure \ref{fig:JHI}) that hosts an aggregation of up to 2,000 harbor seals (\textit{Phoca vitulina}) during the pupping and nursing seasons \citep[i.e., May to August;][]{Womble2020}. In Glacier Bay National Park, harbor seals are considered a ``secondary vital sign," which implies that the status of their population is an indicator for the overall health of the park ecosystem \citep{Moynahan2008}. Studying harbor seal demography is of particular interest to park management because the implications of disturbance differ between adult and pup harbor seals. In particular, harbor seal pups are more vulnerable to disturbance events, such as flushing due to vessel activity \citep{Mathews2016}. Improving our understanding of harbor seal space use and demography helps park managers design regulations that minimize disturbance to the harbor seal population while also granting visitors access to tidewater glaciers, one of the founding mandates of the park \citep{NPS2010, NPS2025}.

The National Park Service conducted aerial transect surveys in Johns Hopkins Inlet to monitor the spatial distribution of hauled out harbor seals. Non-overlapping photos were taken along the flight transects to prevent double-counting and provide systematic sampling of the entire inlet. Altogether, these aerial images covered approximately half of the study area. Trained individuals reviewed the images and recorded the spatial location of each observed seal \citep{Womble2020}. We assume that hauled out seals were observed with probability 1 within the aerial images and probability 0 outside the images, giving rise to compact observation windows \citep{Baddeley2015}. To handle the compact observation windows in the survey domain, we used the windowed SPP likelihood from \citet{Ren2026}
\begin{equation*}
     \big[ \mathbf{s}, \mathbf{n} | \beta_0,  \boldsymbol{\beta}\big] = \frac{\prod_{\{ \forall j, n_j > 0\}}\prod_{i = 1}^{n_j} \lambda(\mathbf{s}_{ij}, \beta_0, \boldsymbol{\beta})}{n! \exp\bigl( \Lambda(\cup_j \mathcal{S}_j, \beta_0, \boldsymbol{\beta}) \bigr)},
\end{equation*}
for $i = 1, \dots, n$ individuals and $j = 1, \dots, J$ compact windows and where $\mathbf{s} = \{s_{ij}\}$ contains the set of observed locations for the $i$th individual in the $j$th window, $\mathbf{n} = (n_1, \dots, n_J)^\prime$ where $n_j$ denotes the number of observation for the $j$th window, $n = \sum_{j = 1}^J n_j$, and $\mathcal{S}_j$ denotes the domain of the $j$th window. 

For surveys taken in June (i.e., the height of pupping) each seal was marked as either an adult or a pup. Pups were almost always accompanied by an adult, therefore we chose to model the location of harbor seal adults and used a binary mark $m_i$ to indicate whether adults were paired with a pup ($m_i = 1$) or solitary ($m_i = 0$). 

We modeled the SPP intensity and mark probability as $\lambda(\mathbf{s}_{ij}, \boldsymbol{\beta}_+) = \exp\{\beta_0 + \mathbf{x}^\prime(\mathbf{s}_{ij})\boldsymbol{\beta}_{(1:2)} + \mathbf{z}^\prime(\mathbf{s}_{ij})\boldsymbol{\beta}_{(3:5)}\}$ and 
$p_i = \text{logit}\big(\alpha_0 +  \mathbf{v}^\prime(\mathbf{s}_{ij}) \boldsymbol{\alpha}_{(3:5)} + \alpha_6\lambda(\mathbf{s}_{ij}, \boldsymbol{\beta}_+)\big)$, respectively, where $\mathbf{x}(\mathbf{s}_{ij})$ consist of ice and bathymetry at adult location $\mathbf{s}_{ij}$. The terms $\mathbf{z}(\mathbf{s}_{ij})$ and $\mathbf{v}(\mathbf{s}_{ij})$ represent neural network functions evaluated at $\mathbf{s}_{ij}$ and were trained using the adult locations and binary demography indicators (i.e., marks), respectively. We used a Bernoulli distribution for the conditional mark distribution $[\mathbf{m}  | \mathbf{s}, n, \boldsymbol{\beta}_+]$. We fit the MPP model using the VERB algorithm and the logistic regression CAVI algorithm (Appendix A) to the June 21, 2007 survey data ($n = 823$; Figure \ref{fig:JHI}).

\begin{figure}
    \centering
    \includegraphics[width =0.6\linewidth]{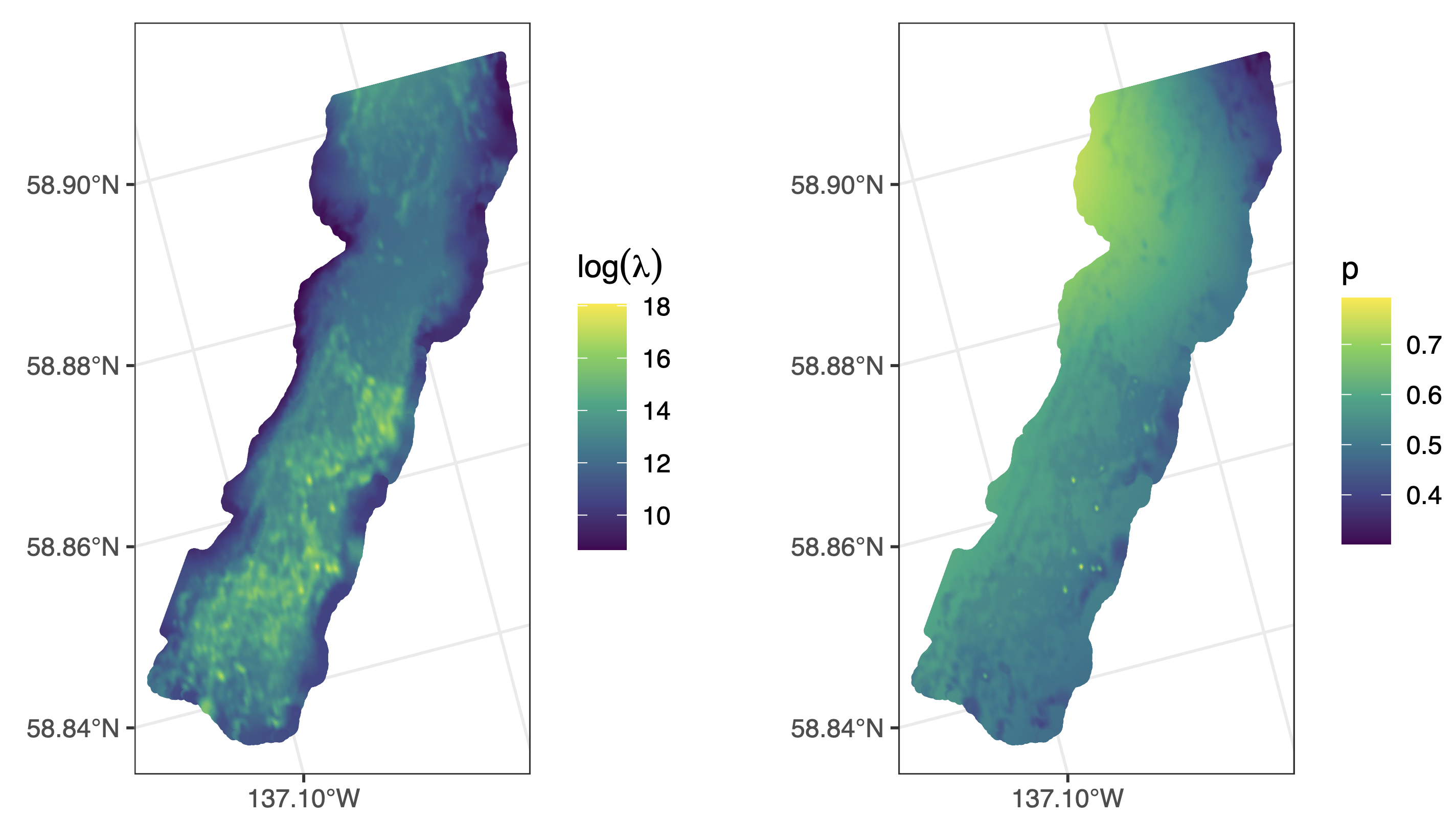}
    \caption{Posterior log intensity (left) and probability of an adult being paired with a pup (right) of harbor seal adults across the study domain on June 21, 2007.}
    \label{fig:seal_post}
\end{figure}

The VERB algorithm required approximately 1.5 minutes using a machine with 12 cores and 32 GB of RAM for $L = 290{,}367$ quadrature points. The acceptance rates for stages two and three were 0.35 and 0.95, respectively. Table 4 shows the posterior mean and 95\% credible intervals for each coefficient associated with an environmental covariate. Figure \ref{fig:seal_post} shows the posterior mean log intensity and probability an adult is paired with a pup across the entire study domain. 

\begin{table}
    \centering
    \begin{tabularx}{0.85\textwidth}{X X X}
        \toprule
         &  posterior mean & 95\% credible interval \\
         \hline
         $\beta_0$ & 13.91 &  (13.80, 14.02)\\
         $\beta_{\text{ice}}$ &  0.76 &  (0.70, 0.82) \\
         $\beta_{\text{bath}}$ & -0.51 & (-0.60, -0.43) \\
         \hline
         $\alpha_0$ & 0.32 & (0.10, 0.53)\\
         $\gamma$ &  0.05 & (-0.09, 0.21)\\
         \bottomrule
    \end{tabularx}
    \caption{Posterior summary of intensity and mark coefficients.}
\end{table}

Our model allowed us to infer that ice and bathymetry had significant positive and negative effects on adult locations, respectively. The effect of the spatial intensity on demography was estimated to be weakly positive. This supports literature that nursing mothers tend to congregate in particularly desirable regions \citep[i.e., areas with large, slow-moving icebergs;][]{Kaluzienski2025}. Although only approximately half of the study domain was observed through the aerial survey, we were able to obtain posterior heat maps across the entire inlet, which could then be used to simulate adult locations and whether they are paired with a pup in originally unobserved regions. Furthermore, we can use the fitted model to obtain a posterior predictive distribution for derived quantities, such as the total number of adults, pups, and/or total seals on ice.

\section{Discussion}

Marked point process models are a powerful method for analyzing spatial point pattern data with associated marks. While the properties and types of marked point processes are well-studied, the literature for practically fitting these models remains relatively limited. Approximate Bayesian inference using INLA has been used to fit MPP models, but exact Bayesian inference from the joint posterior distribution still relies on traditional MCMC, which can be prohibitively slow for large and/or high-resolution spatial data.

A more modern approach, variational inference, has been a popular alternative to MCMC due to its computational speed and scalability for large datasets. However, VI, especially under the mean-field variational family assumption, has been known to underestimate uncertainty \citep{Blei2017}. Furthermore, it is an approximate method and typically assumes that the parameters are independent, which is often violated in real data scenarios. 

Alternatively, many recursive Bayes methods have been proposed to perform scalable Bayesian inference, especially for ecological models \citep{McCaslin2020, Leach2022, Hooten2023, Hooten2024, Ren2026}. Recursive Bayes is attractive because of its natural application to Bayesian hierarchical models \citep{McCaslin2020}. Additionally, it often allows for exact Bayesian inference on the joint posterior distribution, which can be helpful for obtaining accurate inference on derived quantities. Recursive Bayes, however, can experience other potential pitfalls such as sample degeneracy, also known as particle collapse, especially for high-dimensional parameter spaces \citep{Barreto2026, Scharf2025, Taylor2025, Yoo2026}.

We proposed a new class of recursive Bayes methods that combines the strengths of VI and traditional MCMC in a multi-stage construction, which we refer to as the Variational Exact Recursive Bayes (VERB) algorithm to fit marked point process models. VERB leverages the speed of VI and parallel computing resources to obtain improved proposal distributions that can help mitigate sample degeneracy within recursive Bayes algorithms. In subsequent stages, the improved proposals are corrected using an MH ratio to obtain exact Bayesian inference on the joint posterior distribution. When compared to a conventional single-stage MCMC algorithm, VERB produces equivalent inference on parameters while substantially improving computational efficiency. Although MPP models demonstrate a scenario where VERB can be particularly helpful in improving computational efficiency, the general VERB strategy (i.e., using variational distributions as a proposal distribution and applying an MH correction) can generally be useful for fitting expensive models where exact Bayesian inference from the joint posterior distribution is desired.

VERB may also be considered for fitting alternative MPP models. For instance, it is common to model preferentially sampled data using an MPP where the spatial point process is modeled conditional on the mark process \citep{Pennino2019}. Although it is distinct from the MPP model presented in Section 2, VERB may be extended to fit such a model. Additionally, modeling the spatial point process $[S]$ as a self-exciting point process, such as the Hawkes Process \citep{Hawkes1971}, may be helpful for analyzing species that exhibit clustering due to social structure.

\section*{Appendix A}
To construct a CAVI algorithm for logistic regression, we consider a classic Bayesian logistic regression model
\begin{align}
    [\mathbf{y} | \boldsymbol{\beta}] &=  \prod_{i = 1}^n \text{Bern}(p_i)\\
    [\boldsymbol{\beta}] &= \text{N}(\boldsymbol{\mu}_0, \boldsymbol{\Sigma}_0),
\end{align} where $\text{logit}(p_i) = \mathbf{x}^\prime_i\boldsymbol{\beta}$.

To facilitate conjugate updates necessary for CAVI, we first augment our data with local P\'olya-Gamma (PG) variables $\mathbf{z}_i \sim \text{PG}(1, \mathbf{x}^\prime_i\boldsymbol{\beta})$, which will allow for conjugate updates for both $\boldsymbol{\beta}$ and $\mathbf{z}$ \citep{Polson2013}. We then posit a mean-field variational family $\mathcal{Q}$ such that a generic member of the family can be expressed as $[\boldsymbol{\beta}, \mathbf{z}]_q = [\boldsymbol{\beta}]_{q}\prod_{i = 1}^n [z_i]_q.$ To find the optimal member $[\boldsymbol{\beta}, \mathbf{z}]_{q^*}$, we perform coordinate ascent variational inference \citep[CAVI;][]{Ghahramani2001, Blei2017} algorithm as presented in \citet{Durante2018} to iteratively update each variational factor until the evidence lower bound \citep[ELBO;][]{Blei2017} converges. The algorithm is summarized in Algorithm 2.
\begin{algorithm}
    \setstretch{1.5}
    \footnotesize
    \DontPrintSemicolon
    \SetAlgoLined
    Initialize $\xi_1^{(0)}, \dots, \xi_n^{(0)}$.

    \For{$t = 1$ until $\text{ELBO}([\boldsymbol{\beta}, \mathbf{z}]_q)$ converges}{

        \textbf{Maximize} $\text{ELBO}\big( [\boldsymbol{\beta}]_q \prod_{i = 1}^n [z_i]_q^{(t-1)}\big)$ w.r.t. $[\boldsymbol{\beta}]_q$. This results in a Gaussian density for $[\boldsymbol{\beta}]_q^{(t-1)}$ with natural parameters
        
            \Indp
            
            $\boldsymbol{\lambda}_1^{(t)} = \mathbf{X}^\prime (\mathbf{y} - 0.5\cdot \mathbf{1}_n) + \boldsymbol{\Sigma_0}^{-1}\boldsymbol{\mu}_0$\\
            $\boldsymbol{\lambda}_2^{(t)} = -0.5 \Big( \boldsymbol{\Sigma}_0^{(-1)} + \mathbf{X}^\prime \bar{\mathbf{Z}}^{(t-1)}\mathbf{X\Big)}$

            where $\bar{\boldsymbol{Z}}^{(t-1)} = \text{diag}\bigg\{ 0.5\Big[\xi_1^{(t-1)}\Big]^{-1} \text{tanh}\Big(0.5\cdot\xi_1^{(t-1)}\Big), \dots, 0.5\Big[\xi_n^{(t-1)}\Big]^{-1} \text{tanh}\Big(0.5\cdot\xi_n^{(t-1)}\Big) \bigg\}$
            
            \Indm

        Thus, $[\boldsymbol{\beta}]_q^{(t)} = \text{N}(\boldsymbol{\mu}^{(t)}, \boldsymbol{\Sigma}^{(t)})$ with

            \Indp

            $\boldsymbol{\mu}^{(t)} = [-2\boldsymbol{\lambda}_2^{(t)}]^{-1} \boldsymbol{\lambda}_1^{(t)}$\\
            $\boldsymbol{\Sigma}^{(t)} = [-2\boldsymbol{\lambda}_2^{(t)}]^{-1}$.

            \Indm

        \textbf{Maximize} $\text{ELBO}\big( [\boldsymbol{\beta}]_q^{(t)} \prod_{i = 1}^n [z_i]_q\big)$ w.r.t. $\prod_{i = 1}^n [z_i]_q$. This results in a PG density with natural parameters

            \Indp

            $\phi_i^{(t)} = -0.5 \Big[ \mathbf{x}_i^\prime \boldsymbol{\Sigma}^{(t)} \mathbf{x}_i + \big(\mathbf{x}_i^\prime \boldsymbol{\mu}^{(t)}\big)^2\Big]$
            for $i = 1, \dots, n$.

            \Indm
            
        Thus, $[z_i]_q^{(t)} = \text{PG}\big(1, \xi_i^{(t)}\big)$ with

            \Indp

            $\xi_i^{(t)} = \Big[-2 \phi_i^{(t)}\Big]^{1/2}$ for $i = 1, \dots, n$.

            \Indm
    }
    
    \caption{CAVI for logistic regression}
\end{algorithm}

\section*{Appendix B}

To fit a Poisson regression model using VI, we consider a classic Poisson regression model
\begin{align}
    [\mathbf{y} | \boldsymbol{\beta}] &= \prod_{i = 1}^n \text{Pois}(\lambda_i)\\
     [\boldsymbol{\beta}] &= \text{N}(\boldsymbol{\mu}_0, \boldsymbol{\Sigma}_0),
\end{align}
where $\lambda_i = \exp\{ \mathbf{x}_i^\prime \boldsymbol{\beta}\}$. 

Note that we do not have a conjugate update for $\boldsymbol{\beta}$. Thus, instead of using CAVI, we use a fixed-form variational Bayes algorithm, which minimizes the KL divergence between the target posterior distribution and a variational distribution in the exponential family \citep{Honkela2010}. We choose to approximate the posterior distribution using a multivariate Gaussian distribution with variational parameters $\boldsymbol{\mu}$ and $\boldsymbol{\Sigma}$. 

The ELBO can then be expressed as
\begin{align}
    \text{ELBO}([\boldsymbol{\beta}]_q) &\propto \mathbb{E}\big( \log[\boldsymbol{\beta} | \mathbf{y}]\big) - \mathbb{E}\big( \log[\boldsymbol{\beta}] \big)\\
    &\propto \sum_{i = 1}^n y_i \Big[ \mathbf{x}_i^\prime \boldsymbol{\mu} - \exp\big\{ \mathbf{x}_i^\prime \boldsymbol{\mu} + 0.5 \mathbf{X}^\prime \boldsymbol{\Sigma} \mathbf{X} \big\}\Big]\\
    & \, \, \, \, \, \, \, - 0.5 (\boldsymbol{\mu} - \boldsymbol{\mu}_0)^\prime \boldsymbol{\Sigma}_0^{-1} (\boldsymbol{\mu} - \boldsymbol{\mu}_0).
\end{align}

\citet{Challis2013} proved that a strictly log-concave likelihood (e.g., Poisson regression) results in an ELBO that is jointly concave with respect to $\boldsymbol{\mu}$ and $\boldsymbol{\Sigma}$. Thus, we use the gradients to iteratively update the variational parameters. Taking the gradient of the ELBO with respect to $\boldsymbol{\Sigma}$ gives us the closed-form update
\begin{equation}
     \boldsymbol{\Sigma}^{(t)} = (\boldsymbol{\Sigma}_0^{-1} + \mathbf{X}^T \mathbf{W}^{(t)} \mathbf{X})^{-1},
\end{equation}
where $\tilde{\boldsymbol{\lambda}}^{(t)} = \exp\big\{\mathbf{X}\boldsymbol{\mu}^{(t-1)} + 0.5 \cdot \text{diag}(\mathbf{X} \boldsymbol{\Sigma} \mathbf{X}^T)\big\}$ and $\mathbf{W}^{(t)} = \text{diag}(\tilde{\boldsymbol\lambda})$.
We do not have a closed-form solution for the gradient with respect to $\boldsymbol{\mu}$, so we use Newton-Raphson to find the optimal variational parameter $\hat{\boldsymbol{\mu}}$. Conveniently, the Hessian for $\boldsymbol{\mu}$ is equivalent to the update for $\boldsymbol{\Sigma}$. The full algorithm is summarized in Algorithm 3.

\begin{algorithm}[htpb]
\DontPrintSemicolon
\SetAlgoLined
Initialize $\boldsymbol{\mu}^{(0)}$
\BlankLine

\For{$t = 1$ until $\text{ELBO}([\boldsymbol{\beta}]_q)$ converges}{
    \textbf{Update} $\boldsymbol{\Sigma}$:

    \Indp

    $\tilde{\boldsymbol{\lambda}}^{(t)} = \exp\big\{\mathbf{X}\boldsymbol{\mu}^{(t-1)} + 0.5 \cdot \text{diag}(\mathbf{X} \boldsymbol{\Sigma} \mathbf{X}^T)\big\}$\\

    $\mathbf{W}^{(t)} = \text{diag}(\tilde{\boldsymbol\lambda})$
    
    $\boldsymbol{\Sigma}^{(t)} = (\boldsymbol{\Sigma}_0^{-1} + \mathbf{X}^T \mathbf{W}^{(t)} \mathbf{X})^{-1}$\;

    \Indm
    
    \BlankLine

    \textbf{Update} $\boldsymbol{\mu}$:

    \Indp
    
    $\mathbf{g}^{(t)} =\mathbf{X}^T(\mathbf{y} - \tilde{\boldsymbol{\lambda}}^{(t)}) - \boldsymbol{\Sigma}_0^{-1}(\boldsymbol{\mu} - \boldsymbol{\mu}_0)$\\
    $\boldsymbol{\mu}^{(t)} = \boldsymbol{\mu}^{(t-1)} + \big(\boldsymbol{\Sigma}^{(t)}\big)^{-1} \mathbf{g}^{(t)}$
}
\caption{Gaussian Variational Inference for Poisson Regression}
\label{algo:pois_vi}
\end{algorithm}

\section*{Appendix C}

To construct a CAVI algorithm for negative binomial regression, we consider a negative binomial regression model with heterogeneous failure probability $p_i$ and global dispersion parameter $\phi$:
\begin{align}
    [\mathbf{y} | \boldsymbol{\beta}, \phi] &= \prod_{i = 1}^n \text{NB}(p_i, \phi) = \prod_{i = 1}^n \frac{\Gamma(y_i + \phi)}{\Gamma(\phi)\Gamma(y_i + 1)} p_i^{y_i} (1-p_i)^{\phi} \label{eq:prob_NB}\\
    [\boldsymbol{\beta}] &= \text{N}(\boldsymbol{\mu}_0, \boldsymbol{\Sigma}_0),
\end{align}
where $p_i = \text{logit}^{-1}\big(\mathbf{x}_i^\prime \boldsymbol{\beta}\big) = \exp\{\mathbf{x}_i^\prime \boldsymbol{\beta}\}\backslash \big(1 + \exp\{\mathbf{x}_i^\prime \boldsymbol{\beta}\}\big)$. 

The likelihood can be rewritten as
\begin{equation}
    [\mathbf{y} | \boldsymbol{\beta}, \phi] = \prod_{i = 1}^n \text{NB}(p_i, \phi) = \prod_{i = 1}^n \frac{\Gamma(y_i + \phi)}{\Gamma(\phi)\Gamma(y_i + 1)} \frac{\exp\{\mathbf{x}_i^\prime \boldsymbol{\beta}\}^{y_i}}{\big( 1 + \exp\{ \mathbf{x}_i^\prime \boldsymbol{\beta}\}\big)^{y_i + \phi}}.
\end{equation}

Although it is important to account for the overdispersion in the data by estimating $\phi$, we are primarily interested in inference on $\boldsymbol{\beta}$. Furthermore, treating $\phi$ as fixed allows us to derive conjugate updates for a CAVI algorithm after performing a P\'olya-Gamma data augmentation. Thus, we use an empirical Bayes plug-in estimator for $\phi$. 

The P\'olya-Gamma identity from \citet{Polson2013} states that,
\begin{equation}
    \frac{\exp\{\mathbf{x}_i^\prime \boldsymbol{\beta}\}^{y_i}}{\big( 1 + \exp\{ \mathbf{x}_i^\prime \boldsymbol{\beta}\}\big)^{y_i + \phi}} = 2^{-(y_i + \phi)}\exp\{\kappa_i \mathbf{x}^\prime_i \boldsymbol{\beta}\} \int_0^\infty \exp\bigg\{ - \frac{z_i(\mathbf{x}_i^\prime \boldsymbol{\beta})^2}{2}\bigg\}[z_i | y_i + \phi, 0]\text{d}z_i,
\end{equation}
where $\kappa_i = 0.5(y_i - \phi)$. Thus, we augment local P\'olya-Gamma variables $z_i \sim \text{PG}(y_i + \phi, 0)$ and posit a mean-field variational family $\mathcal{Q}$ such that a generic member of the family can be expressed as $[\boldsymbol{\beta}, \mathbf{z}]_q = [\boldsymbol{\beta}]_{q}\prod_{i = 1}^n [z_i]_q$. The CAVI algorithm is summarized in Algorithm 4. Similar to the CAVI algorithm for logistic regression \citep[Appendix A;][]{Durante2018}, we observed that the CAVI algorithm for negative binomial regression tended to underestimate variance and covariance values for $\boldsymbol{\Sigma}$ and using it to parameterize a proposal distribution resulted in poor MH acceptance rates.   

Recall that we used the probability parameterization of the negative binomial likelihood \eqref{eq:prob_NB}. However, for count data, we are often interested in inference on the regression coefficients $\boldsymbol{\beta}$ as they relate to the mean of the data, which we denote as $\mu_y$.

\citet{Hilbe2011} showed that the dispersion parameter $\phi$ is identical between the mean \eqref{eq:mean_NB} and probability \eqref{eq:prob_NB} parameterizations. Additionally, the regression coefficients $\boldsymbol{\beta}$ are identical aside from the intercept $\beta_0$, which is shifted by a factor of $\log(\phi)$: $\beta_{0, \text{mean}} = \beta_{0, \text{prob}} + \log(\phi).$ Thus, after performing the translation for $\beta_{0, \text{prob}}$, we can obtain inference for the regression coefficients $\boldsymbol{\beta}$ from the mean-dispersion parameterization \eqref{eq:mean_NB}.

\begin{algorithm}
    \setstretch{1.5}

    \DontPrintSemicolon
    \SetAlgoLined
    Initialize $\xi_1^{(0)}, \dots, \xi_n^{(0)}$.

    \For{$t = 1$ until $\text{ELBO}([\boldsymbol{\beta}, \mathbf{z}]_q)$ converges}{

        \textbf{Maximize} $\text{ELBO}\big( [\boldsymbol{\beta}]_q \prod_{i = 1}^n [z_i]_q^{(t-1)}\big)$ w.r.t. $[\boldsymbol{\beta}]_q$. This results in a Gaussian density for $[\boldsymbol{\beta}]_q^{(t)}$ with natural parameters
        
            \Indp
            
            $\boldsymbol{\lambda}_1^{(t)} = 0.5 \mathbf{X}^\prime (\mathbf{y} - \phi \mathbf{1}_n) + \boldsymbol{\Sigma}_0^{-1}\boldsymbol{\mu}_0$\\
            $\boldsymbol{\lambda}_2^{(t)} = -0.5 \Big( \boldsymbol{\Sigma}_0^{-1} + \mathbf{X}^\prime \bar{\mathbf{Z}}^{(t-1)}\mathbf{X}\Big)$,
            
            \Indm

        where $\bar{\mathbf{Z}}^{(t-1)} = \text{diag}\left( \frac{y_1 + \phi}{2 \xi_1^{(t-1)}} \tanh\left(\frac{\xi_1^{(t-1)}}{2}\right), \dots, \frac{y_n + \phi}{2 \xi_n^{(t-1)}} \tanh\left(\frac{\xi_n^{(t-1)}}{2}\right) \right)$.\\

        Thus, $[\boldsymbol{\beta}]_q^{(t)} = \text{N}(\boldsymbol{\mu}^{(t)}, \boldsymbol{\Sigma}^{(t)})$ with

            \Indp

            $\boldsymbol{\mu}^{(t)} = [-2\boldsymbol{\lambda}_2^{(t)}]^{-1} \boldsymbol{\lambda}_1^{(t)}$\\
            $\boldsymbol{\Sigma}^{(t)} = [-2\boldsymbol{\lambda}_2^{(t)}]^{-1}$.

            \Indm

        \textbf{Maximize} $\text{ELBO}\big( [\boldsymbol{\beta}]_q^{(t)} \prod_{i = 1}^n [z_i]_q\big)$ w.r.t. $\prod_{i = 1}^n [z_i]_q$. This results in a PG density with natural parameters

            \Indp

            $\rho_i^{(t)} = -0.5 \Big[ \mathbf{x}_i^\prime \boldsymbol{\Sigma}^{(t)} \mathbf{x}_i + \big(\mathbf{x}_i^\prime \boldsymbol{\mu}^{(t)}\big)^2\Big]$
            for $i = 1, \dots, n$.

            \Indm
            
        Thus, $[z_i]_q^{(t)} = \text{PG}\big(y_i + \phi, \xi_i^{(t)}\big)$ with

            \Indp

            $\xi_i^{(t)} = \Big[-2 \rho_i^{(t)}\Big]^{1/2}$ for $i = 1, \dots, n$.

            \Indm
    }
    
    \caption{CAVI for negative binomial regression}
\end{algorithm}

\newpage

\bibliographystyle{cas-model2-names}
\bibliography{spatial_refs}

\end{document}